# Intrinsic and extrinsic emissive centers in ultrasmall Mn-doped gradient-alloyed chalcopyrite quantum dots

Xingyan Zhang,[1] Qin Ling,[1] Xinyue Wang,[1] Xinze Yu,[1] Wenwen Lu,[1] and Jiyang Fan[1,2,a)]

[1]School of Physics, Southeast University, Nanjing 211189, P. R. China
[2]Key Laboratory of Quantum Materials and Devices of Ministry of Education, Southeast University, Nanjing 211189, P. R. China

**ABSTRACT:** Understanding doping effects in ultrasmall heterostructured quantum dots is crucial for functional photonics but remains elusive. Here, we resolve this in 1–3 nm Mn-doped gradient-alloyed Cu–In–S/ZnS heterostructured quantum dots, where intrinsic and extrinsic emissive centers coexist. Remarkably, the $Mn^{2+}$ dopants exhibit two distinct millisecond-lived emission bands, which we attribute to dopants occupying two chemically distinct environments: the distorted interfacial region and the more symmetric Zn-rich outer region. These long-lived extrinsic emissions compete with nanosecond-scale intrinsic defect luminescence from the alloyed core. Unlike the temperature-insensitive intrinsic emission, the dominant $Mn^{2+}$ band shows a pronounced monotonic blue shift with rising temperature, revealing their starkly different electron–phonon coupling and local crystal field susceptibility. Our findings uncover a rich interplay between dopant sites and host states in the strong-confinement regime, providing a new platform for designing multifunctional emissive centers in a single ultrasmall nanoparticle.

[a)]Author to whom correspondence should be addressed: jyfan@seu.edu.cn

Semiconductor quantum dots (QDs) exhibit unique photonic properties arising from three-dimensional carrier confinement, enabling broad applications in quantum photonics, optoelectronics, and biomedicine.[1–3] Early work focused on II–VI and IV–VI QDs (e.g., CdSe, PbS), but heavy-metal toxicity limits their practical use. Group I–III–VI QDs have attracted growing interest[4–12] as nontoxic alternatives and as model systems for studying defect physics. Among them, chalcopyrite Cu–In–S (CIS) QDs are particularly appealing due to tunable near-infrared to visible emission, large Stokes shifts, and low biotoxicity.[13–15] CIS QDs possess abundant intrinsic defects governing their optical properties, though their precise roles remain unclear.[16,17]

Constructing heterostructures enhances luminescence efficiency and stability,[18–21] and modifies emission, yet the underlying mechanisms, particularly cation diffusion and interfacial alloying, remain debated.[22–24] Meanwhile, doping with transition-metal ions such as $Mn^{2+}$ offers routes to engineer optical functionality[25,26] toward applications in bioimaging, anti-counterfeiting, and encryption.[27,28] $Mn^{2+}$ emission is sensitive to local coordination and crystal field.[29,30] However, Mn-doping studies have focused on II–VI systems,[31,32] and the behavior of $Mn^{2+}$ in chalcopyrite heterostructures, particularly its spatial distribution and interplay with intrinsic emitters in defect-rich QDs, remains largely unexplored.

Here, we investigate the photophysical properties of ultrasmall Mn-doped CIS/ZnS heterostructured QDs (CIS/ZnS:Mn) hosting both intrinsic and extrinsic emissive centers. $Mn^{2+}$ ions exhibit two distinct millisecond-scale emission bands originating from interfacial alloyed and shell regions, coexisting with nanosecond-scale intrinsic-defect emission. Temperature-dependent spectroscopy reveals their distinct responses to lattice temperature, uncovering the strong sensitivity of $Mn^{2+}$ emission to local crystal fields. Our results elucidate the interplay of intrinsic and extrinsic emitters and provide insights for designing multifunctional photonic materials.

X-ray diffraction (XRD) reveals chalcopyrite structure of CIS QDs [Figs. 1(a) and 1(c)]. There are no $Cu_xS$ byproducts. The broad diffraction peaks reveal small particle sizes and low crystallinity. Upon coating, diffraction peaks shift to higher angles due to ZnS shelling and interfacial alloying from cation diffusion. Mn doping further shifts the (204) peak to higher angles owing to continued Zn interdiffusion and interfacial alloying during doping. Average sizes from Scherrer equation [$D = 0.9\lambda/(\beta\cos\theta)$, $\lambda = 0.154$ nm][33] are 2.3, 2.5, and 2.5 nm for CIS, CIS/ZnS, and CIS/ZnS:Mn QDs. No MnS impurity is detected (Fig. S1). Raman spectra [Fig. 1(b)] show characteristic $A_1$ mode of chalcopyrite CIS at 294 $cm^{-1}$.[34] After shelling, a ZnS LO-phonon-mode appears at 328 $cm^{-1}$.[35] Upon Mn doping, the relative LO-peak intensity decreases, suggesting $Mn^{2+}$-perturbation of lattice vibrations.

Transmission electron microscopy (TEM) reveals average sizes of 2.02, 2.05, and 2.21 nm for CIS, CIS/ZnS, and CIS/ZnS:Mn QDs [Fig. 1(d)], without apparent lattice fringes; selected-area electron diffraction (SAED) patterns are halo-like, indicating low crystallinity, though diffraction rings of CIS (204)/(228) planes are resolved. Core/shell structures are not resolvable due to ultrasmall sizes and similar CIS/ZnS lattice constants, further blurred by Cu–In–Zn–S alloyed interfaces.[36–38] Scanning electron microscopy (SEM)-energy-dispersive X-ray spectroscopy (EDS) mapping shows homogeneous Cu, In, S, Zn, and Mn distributions (Figs. S2–S4); atomic ratios (Table 1) confirm Zn and Mn incorporation. Scanning transmission electron microscopy-EDS mapping (Figs. S5–S7) supports these results. Corrected atomic ratios after rough Cu-background (from TEM holder[39]) subtraction (Fig. S8, Table S1) agree with SEM data. EDS spatial resolution precludes single-particle elemental mapping or identification of Mn doping sites in ultrasmall QDs.[40,41] Owing to the ultrasmall size and cation interdiffusion, we do not claim a sharp three-layer geometry; rather, “core”, “interfacial region”, and “shell” refer to local emission environments with different compositions and crystal fields. STEM-EDS mapping shows uniform distribution of Cu, In, Zn, S, and Mn with no macroscopic phase separation (Figure S9). We therefore describe the structure as a Zn-rich alloyed system, with $Mn^{2+}$ in two distinct environments: the alloyed interfacial region and the Zn-rich region.

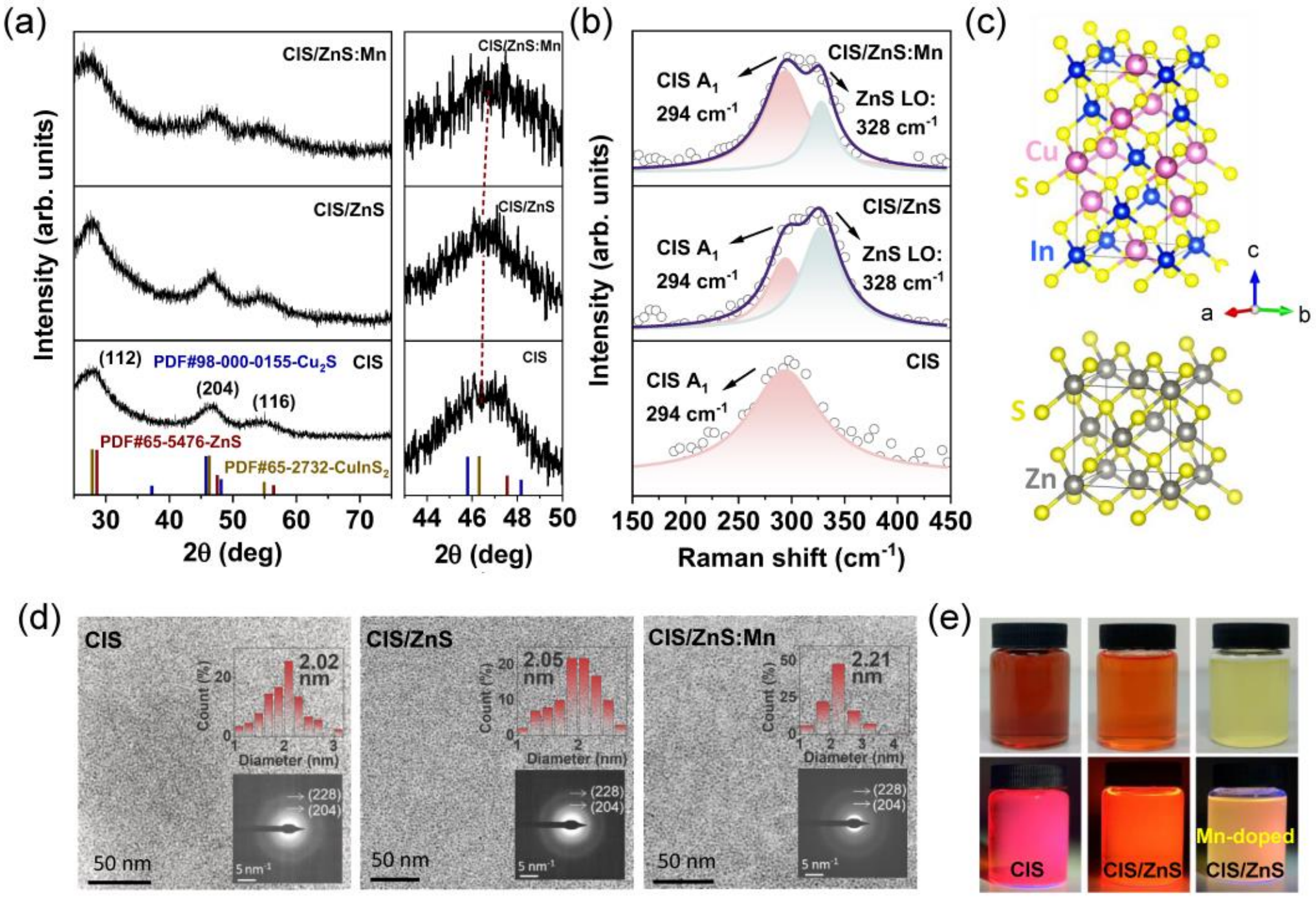

**FIG. 1.** (a) XRD patterns of CIS, CIS/ZnS, and CIS/ZnS:Mn QDs with enlarged (204) peaks. (b) Raman spectra. (c) Crystal structures of chalcopyrite $CuInS_2$ and zinc-blende ZnS. (d) TEM images, SAED patterns, and particle size distributions. (e) Photographs of QD suspensions under daylight (top) and UV illumination (bottom).

**TABLE I.** SEM-EDS elemental ratios of CIS, CIS/ZnS, and CIS/ZnS:Mn QDs.

| Sample | S | Cu | In | Zn | Mn |
| --- | --- | --- | --- | --- | --- |
| CIS | 54.6% | 22.3% | 23.1% | - | - |
| CIS/ZnS | 54.4% | 11.9% | 11.7% | 22.0% | - |
| CIS/ZnS:Mn | 54.6% | 10.8% | 10.4% | 22.0% | 2.2% |

The CIS QDs exhibit a broad, excitation-independent emission band centered at 677 nm [Fig. 2(a)], indicating recombination through localized defect states rather than interband transitions. Such excitation-independent emission is insensitive to size-dependent bandgap variation.[41–44] After shelling, the PL peak blue-shifts to 607 nm while retaining excitation independence [Fig. 2(b)], indicating defect-level modification by interfacial alloying and surface passivation. The Cu–In–Zn–S alloyed interface alters the local crystal field and defect (e.g., copper vacancy, $V_{Cu}$) levels. Consistently, the PLE defect excitation peak shifts from ~600 to ~530 nm upon shelling [Figs. 2(c) and 2(d)], matching the UV–vis absorption shift (580 to 500 nm) (Fig. S10). This confirms that heterostructure formation modifies the localized-state landscape, yielding blue-shifted defect-assisted emission. Time-resolved PL (TRPL) spectra [Fig. 2(e)] follow a stretched-exponential function $I(t) = I_0 \exp(-(t/\tau)^{\beta}) + C$[45] ($\tau$, $\beta$, $C$ represent characteristic lifetime, decay distribution, background). The ensemble-averaged lifetime is $\tau_{\text{ave}} = \tau\Gamma(1/\beta)/\beta$ ($\Gamma$: Gamma function). The fitted $\beta$ values of 0.53 (CIS) and 0.67 (CIS/ZnS) well below unity indicate lifetime dispersion from diverse local fields of intrinsic emitters that yield different trapping/recombination rates. Mean lifetimes of 130.5 ns (CIS) and 195.0 ns (CIS/ZnS) support defect-mediated recombination;[5] the prolonged lifetime after shelling indicates surface-defect passivation.

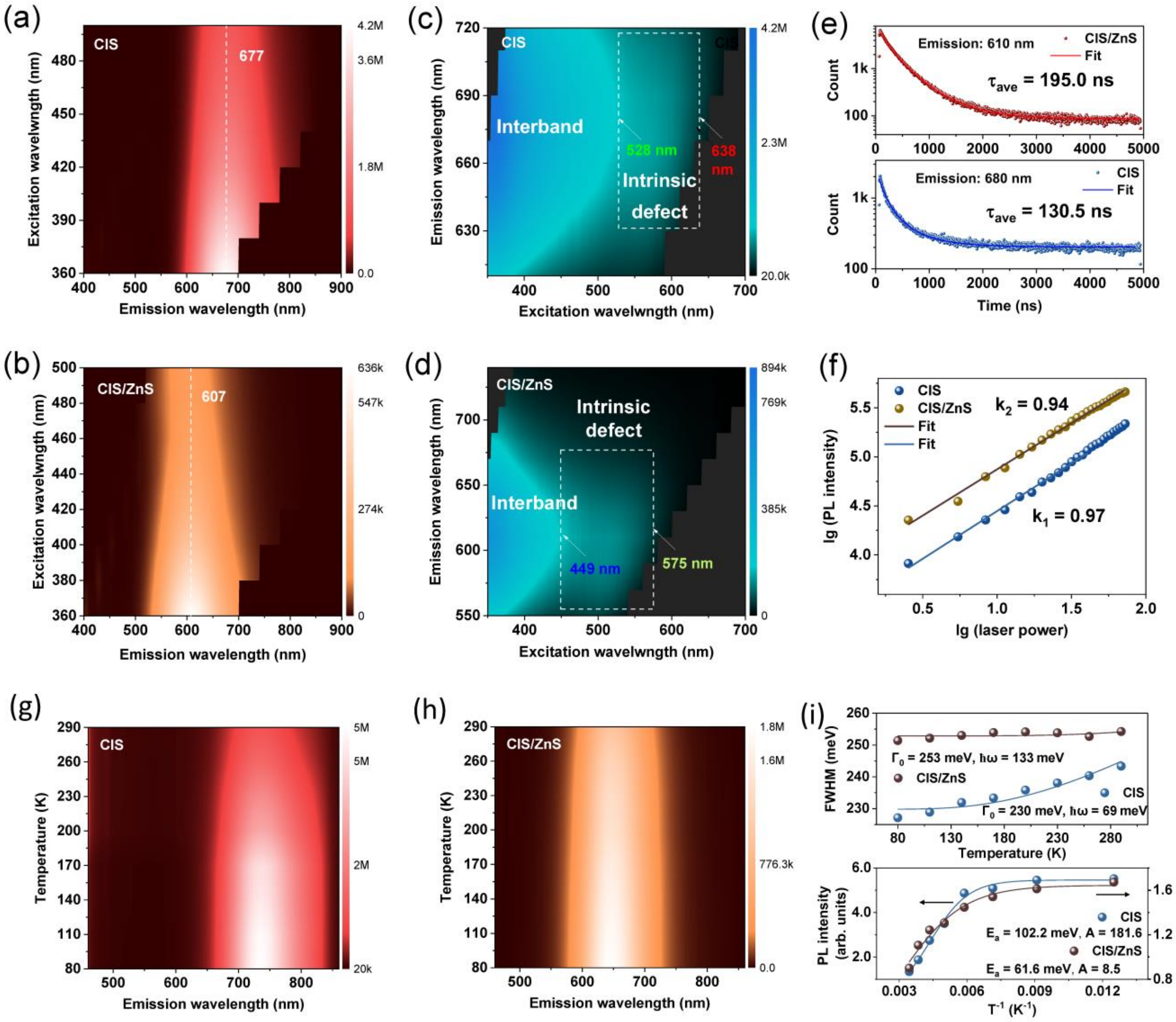

**FIG. 2.** (a–d) PL intensity contour versus excitation and emission wavelengths for QDs in n-hexane. Missing staircase-like regions owe to avoidance of second-order excitation-light diffraction. (e) TRPL spectra fitted by stretched-exponential functions (CIS: $\tau$ = 71.3 ns, $\beta$ = 0.53; CIS/ZnS: $\tau$ = 146.7 ns, $\beta$ = 0.67). (f) Excitation-power-dependent PL intensity (excitation: 360 nm). (g) and (h)

Temperature-dependent PL intensity contour maps for solid-state samples. (i) Arrhenius analysis and temperature-dependent PL FWHM fitted by Eqs. (1) and (2).

The low PL quantum yield (QY) of CIS QDs (0.2%) [Fig. S11(a)] reveals abundant nonradiative centers; rate analysis gives radiative-transition rate $k_r = 1.5 \times 10^4\ \text{s}^{-1}$ ($\tau_r \approx 65.3\ \mu\text{s}$) and nonradiative-transition rate $k_{nr} = 7.6 \times 10^6\ \text{s}^{-1}$ ($\tau_{nr} \approx 130.8$ ns). The four-order-of-magnitude longer $\tau_r$ compared to typical excitonic lifetimes indicates weak optical transitions. Since CIS (space group: $\text{I}\bar{4}2\text{d}$) lacks strict parity constraint, this behavior is attributed to spatially separated donor–acceptor defect states with limited wavefunction overlap in defect-rich CIS. After ZnS coating, QY increases to 4.6% [Fig. S11(b)], with $k_r = 2.4 \times 10^5\ \text{s}^{-1}$ ($\tau_r \approx 4.2\ \mu\text{s}$) and $k_{nr} = 4.9 \times 10^6\ \text{s}^{-1}$ ($\tau_{nr} \approx 204.5$ ns). The ~36% decrease in $k_{nr}$ confirms surface passivation, while 16-fold increase in $k_r$ points to an interfacial emission origin, where the confined alloyed interface enhances donor–acceptor localization and wavefunction overlap, accelerating radiative recombination.

The excitation-power dependence of integrated PL intensity [Figs. 2(f) and S12] follows $I(P) \propto P^{\gamma}$ ($\gamma < 1$: defect luminescence, $1 < \gamma < 2$: interband/excitonic recombination[46–48]). Fitted exponents 0.97 (CIS) and 0.94 (CIS/ZnS) support defect luminescence; the lower $\gamma$ after shelling suggests emission from interfacial regions with fewer emitters. Unlike CIS/ZnS QDs (607 nm, 195.0 ns), control ZnS:Cu QDs (Fig. S13) emit at ~585 nm (Fig. S14 and Table SII) with a 0.5 ns lifetime, excluding shell-Cu-related emission. Both samples show ZnS band-edge excitation, but CIS/ZnS QDs exhibit additional low-energy PLE bands from core/interfacial regions, supporting interface origin of the 607-nm emission.

The temperature-dependent PL (80–290 K) reveals fixed emission peak for CIS and CIS/ZnS QDs [Figs. 2(g) and 2(h)], contrasting with Varshni-type band-edge shifts and confirming defect-mediated recombination. The much higher effective concentration in the solid film causes QD aggregation and light reabsorption, red-shifting both CIS and CIS/ZnS emissions by ~50 nm relative to solution measurements. The PL quenching [Fig. 2(i)] follows the Arrhenius equation:[49]

$$I_{\text{PL}}(T) = \frac{I_0}{1 + A\exp\left(-\frac{E_{\text{a}}}{k_{\text{B}}T}\right)}, \tag{1}$$

where $I_0$, $E_a$, $A$, and $k_{\text{B}}$ are 0-K PL intensity, thermal activation energy, nonradiative-center-related constant, and Boltzmann constant. The fitted parameters are (CIS: $E_{\text{a}} = 102.2$ meV, $A = 181.6$) and (CIS/ZnS: $E_{\text{a}} = 61.6$ meV, $A = 8.5$). Despite the reduced $E_{\text{a}}$ after shelling, the much lower $A$ confirms suppressed nonradiative recombination and improved thermal stability.

The linewidth broadening [Fig. 2(i)] follows:[50]

$$\Gamma(T) = \Gamma_0 \sqrt{\coth\frac{\hbar\omega}{2k_{\text{B}}T}}, \tag{2}$$

where $\Gamma_0$ represents 0-K linewidth and $\hbar\omega$ is the electron-coupled phonon energy. Fitting gives $\Gamma_0 \approx 230$ meV, $\hbar\omega \approx 69$ meV (CIS) and $\Gamma_0 \approx 253$ meV, $\hbar\omega \approx 133$ meV (CIS/ZnS). The larger $\Gamma_0$ (typically $\leq 1$ meV) indicates dominance of the inhomogeneous PL broadening from spatial distribution of emitters in varying crystal fields. The modest increase over 80–290 K (~20 meV for CIS) confirms a secondary role of homogeneous broadening compared to static disorder inherent to defect ensembles. The nearly doubled $\hbar\omega$ after shelling suggests altered local vibrational modes involving interfacial Zn–S or Cu–In–Zn–S, supporting the interfacial emission origin.

Manganese doping modifies the CIS/ZnS QDs. The CIS/ZnS:Mn PL spectrum is asymmetric at

~610 nm [Fig. 3(a)] and deconvolves into three Gaussians at ~546 nm (Subband 1), ~610 nm (Subband 2), and ~631 nm (Subband 3), with distinct excitation dependences indicating multiple origins. CIS:Mn QDs show no $Mn^{2+}$ emission (Figs. S15 and S16) because the narrow CIS optical gap (defect absorption peak: 600 nm, interband absorption peak: 530 nm) [Fig. 2(c)] cannot accommodate the $Mn^{2+}$ $^4T_1 \rightarrow {}^6A_1$ transition. In contrast, the widened CIS/ZnS gap (defect absorption edge: 575 nm, interband absorption edge: 449 nm) [Fig. 2(d)] enables $Mn^{2+}$ emission.[51] The observed $Mn^{2+}$ emission is therefore dominated by $Mn^{2+}$ in the interfacial and shell regions, although a minor core contribution cannot be fully excluded. Because the core/interface boundary is not sharp in 1–3 nm QDs due to cation interdiffusion and alloying, we assign the emission to dominant local environments rather than strict geometric locations. Distinct Subbands 1 (~546 nm) and 2 (~610 nm) suggest different $Mn^{2+}$ coordination environments and crystal-field splitting of $Mn^{2+}$ $3d^5$ levels: stronger fields lower the $^4T_1$ level, red-shifting the emission.[52,53] Reference ZnS:Mn QDs exhibit a single $Mn^{2+}$-emission band at 595 nm with a 0.13 ms lifetime (Fig. S17). Although exact $Mn^{2+}$ sites remain unresolved, Subband 1 is tentatively assigned to $Mn^{2+}$ in the Cu–In–Zn–S interfacial alloy, where mixed Cu/In/Zn–S coordination gives a longer Mn–S bond and weaker ligand field than the ZnS shell, raising the $^4T_1$ energy and causing the blue shift relative to Subband 2. This agrees with the trend that weaker fields blue-shift $Mn^{2+}$ emission.[54,55] Size effects are negligible.[56] Subband 2 is assigned to $Mn^{2+}$ in the shell, close to the ZnS:Mn emission band. This assignment is supported by excitation-dependent PL: short-wavelength excitation preferentially excites the shell, enhancing Subband 2; longer-wavelength excitation favors absorption/energy transfer through the CIS core–interface, increasing Subband 1.

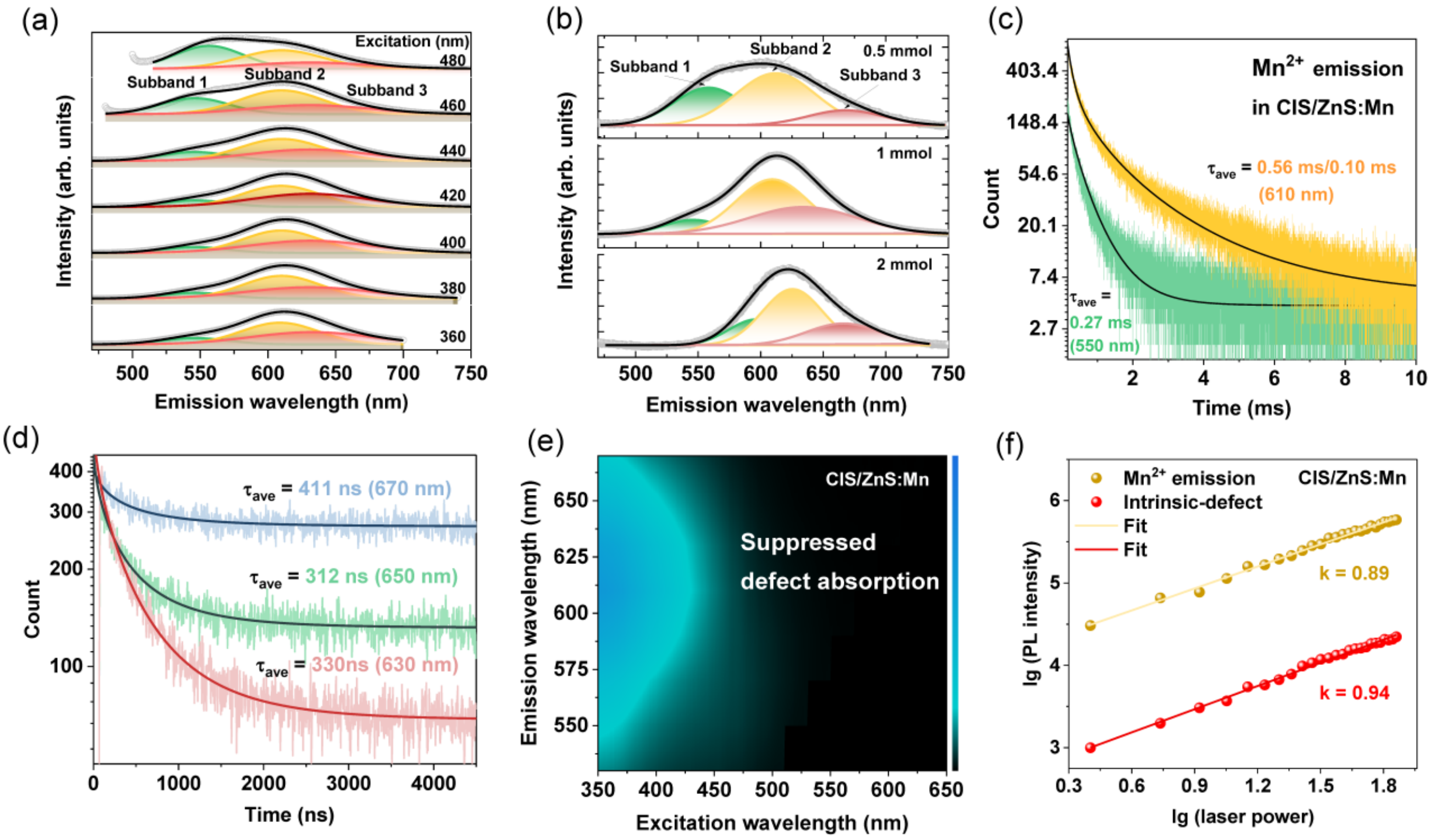

**FIG. 3.** (a) Excitation-dependent PL spectra of CIS/ZnS:Mn QDs with Gaussian-fitted subbands. (b) PL spectra (excitation: 400 nm) of CIS/ZnS:Mn QDs with different $Mn^{2+}$ precursor concentrations. (c)

TRPL spectra with single and double stretched-exponential fits [$\tau/\beta$: 0.2 ms/0.67 ($\tau_{ave} \approx 0.27$ ms) for 550 nm, 0.3 ms/0.52 ($\tau_{ave} \approx 0.56$ ms, 76% of total emission) and 0.1 ms/0.91 (average: 0.10 ms, 24%) for 610 nm]. (d) TRPL spectra at 630–670 nm with single stretched-exponential fits. (e) PL intensity contour versus excitation and emission wavelengths. (f) Excitation-power-dependent PL intensity (excitation: 360 nm) and power-law fit.

Time-resolved PL [Figs. 3(c) and 3(d)] reveals distinct dynamics. The TRPL curves were fitted with stretched-exponential functions. The 550-nm emission follows a single stretched-exponential decay ($\tau_{ave} \approx 0.27$ ms), whereas the 610-nm emission requires a double stretched-exponential fit, yielding a slow component ($\tau_{ave} \approx 0.56$ ms, 76%) and a fast component ($\tau_{ave} \approx 0.10$ ms, 24%). These two components are attributed to $Mn^{2+}$ at the interfacial and Zn-rich regions, respectively, consistent with the two-site model. The different $Mn^{2+}$ lifetimes reflect distinct local fields: Subband 2 (ZnS shell, relatively symmetric) has a longer lifetime due to weak spin-forbidden transition, whereas Subband 1 (interfacial, distorted by lattice mismatch and cation interdiffusion) has enhanced radiative-transition probability and a shorter lifetime. Subband 3 follows a single stretched-exponential decay [Fig. 3(d)], with average lifetimes of 312–411 ns at 650 and 670 nm, where the Subband-2 contribution is strongly reduced. This nanosecond lifetime indicates intrinsic-defect emission. The variation from 312 to 411 ns reflects the distribution of localized defect states, consistent with the inhomogeneous environments of the intrinsic emitters. The PLQY of CIS/ZnS:Mn QDs (excitation: 375 nm) reaches 12.8% [Fig. S11(c)], indicating higher quantum efficiency of $Mn^{2+}$ relative to intrinsic defects. However, since all subbands contribute to this PLQY, radiative and nonradiative rates of a specific subband cannot be separately determined.

PLE spectra [Fig. 3(e)] show that compared with undoped CIS/ZnS, the intrinsic-defect excitation band (~530 nm) is strongly suppressed after Mn doping, indicating $Mn^{2+}$-induced enhanced high-energy excitation and regulation/passivation of host-defect states. Since intrinsic emission is mainly associated with $V_{Cu}$, the suppressed defect excitation/absorption (Fig. S18) suggests that $Mn^{2+}$ partially occupies $V_{Cu}$ sites and repairs some intrinsic defects, diminishing the intrinsic-defect emission [Fig. 3(a)]. The residual $V_{Cu}$-related defects together with interband excitation account for the weakened Subband 3. The high-energy PLE band resembles that of ZnS:Mn, confirming shell contribution, while lower-energy excitation arises mainly from the core–interface region, as ZnS cannot absorb below its bandgap (larger than bulk value of ~3.54 eV due to quantum confinement)[57,58]. The power-dependent PL spectra [Fig. 3(f)] were deconvoluted into Mn-related (Subbands 1 and 2) and defect-related (Subband 3) components. Their integrated intensities follow $I(P) \propto P^{\gamma}$ with $\gamma$ = 0.89 and 0.94, respectively. Both values below unity confirm defect-mediated recombination. The larger $\gamma$ for the intrinsic-defect emission (0.94) than for $Mn^{2+}$ reflects the higher density of intrinsic defects relative to $Mn^{2+}$.

To test the two-site model, we synthesized CIS/ZnS:Mn QDs with Mn precursor amounts of 0.5, 1, and 2 mmol while keeping other conditions unchanged. The PL spectra were deconvoluted into Subbands 1–3 [Fig. 3(b)]. At 0.5 mmol, Subband 1 is relatively strong; with increasing Mn concentration, its intensity decreases markedly and almost disappears at 2 mmol. This evolution indicates that the limited-capacity interfacial $Mn^{2+}$ sites are preferentially occupied at low concentrations, become saturated at higher concentrations, and $Mn^{2+}$ increasingly occupies the ZnS-rich outer shell, accompanied by enhanced Mn–Mn exchange interaction and concentration quenching.

These results support the assignment of Subbands 1 and 2 to distinct $Mn^{2+}$ environments.

Temperature-dependent PL reveals distinct thermal responses of intrinsic and $Mn^{2+}$ emitters in CIS/ZnS:Mn. Upon heating from 80 to 290 K, the overall PL band shows a pronounced blue shift [Fig. 4(a)], unlike the temperature-insensitive emission of undoped QDs. Gaussian deconvolution shows that subband 3 (~631 nm) remains nearly unchanged, subband 2 shifts from 626 to 611 nm, and subband 1 shifts only slightly. These different responses reflect two factors: (i) distinct electronic origins of the intrinsic and extrinsic emissive states, and (ii) spatially varying local crystal fields from core to interface and shell, each experiencing different thermal expansion and electron–phonon coupling. Because an electron localized at a point defect interacts with neighboring ions in a site-specific manner, phonon-assisted transition probabilities become position-dependent along the radial direction of the heterostructure.[59]

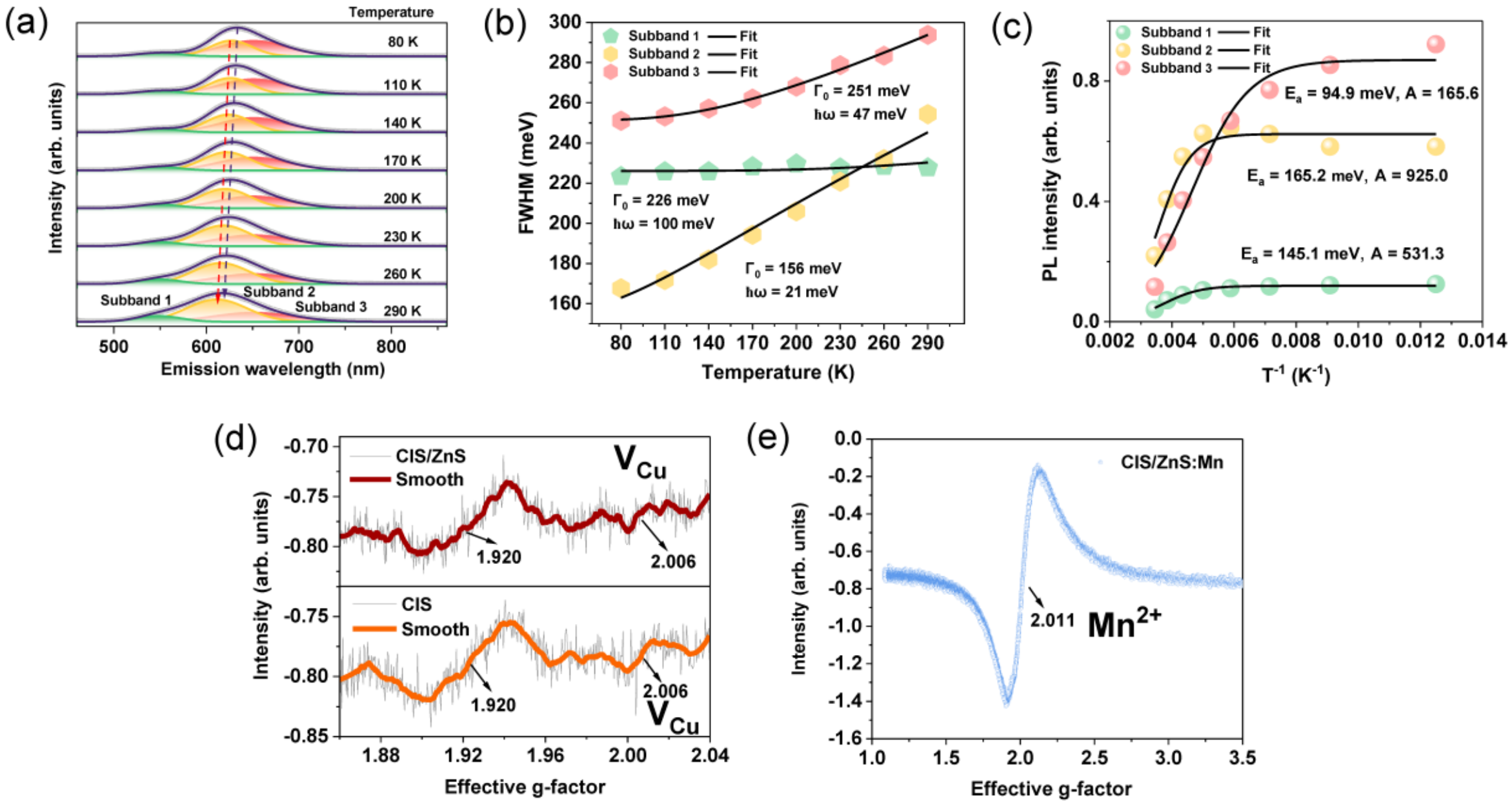

**FIG. 4.** (a) Temperature-dependent PL spectra of CIS/ZnS:Mn QDs with Gaussian-fitted subbands. (b) FWHM vs. temperature for three subbands with fits. (c) Arrhenius plots of subband intensities with thermal-activation fits. EPR spectra of (d) CIS and CIS/ZnS and (e) CIS/ZnS:Mn QDs.

Temperature-dependent FWHM evolution [Fig. 4(b)] further clarifies the local environments of different emitters. From 80 to 290 K, the FWHM increases by 6, 87, and 43 meV for subbands 1, 2, and 3, respectively. Phonon-scattering fitting gives $\Gamma_0$ = 226, 156, and 251 meV and $\hbar\omega$ = 100, 21, and 47 meV for subbands 1–3. The large $\Gamma_0$ values indicate dominant inhomogeneous broadening from diverse local crystal fields. Subband 1 shows a nearly temperature-independent linewidth, suggesting interfacial $Mn^{2+}$ is confined in rigid strained sites with suppressed phonon coupling. Subband 2 exhibits pronounced thermal broadening, indicating strong electron–phonon coupling of $Mn^{2+}$ in the more deformable shell. Subband 3 shows intermediate behavior, but its enhanced broadening relative to undoped CIS/ZnS suggests that Mn-induced strain strengthens phonon coupling of intrinsic emitters.

From 80 to 290 K, the integrated PL intensities of the three subbands exhibit distinct thermal quenching, supporting different origins. Arrhenius fitting [Fig. 4(c)] gives ($E_a$, $A$) = (145.1 meV, 531.3) for subband 1 (interfacial $Mn^{2+}$), (165.2 meV, 925.0) for subband 2 (shell $Mn^{2+}$), and (94.9 meV, 165.6) for subband 3 (intrinsic defects). Interfacial $Mn^{2+}$ shows moderate $E_a$ and suppressed nonradiative pathways, yielding superior thermal stability. Shell $Mn^{2+}$ has a higher barrier but larger $A$, indicating abundant nonradiative channels and more pronounced quenching. Intrinsic defects show the lowest $E_a$, reflecting shallow states susceptible to thermal activation, demonstrating that the local-potential landscapes of intrinsic and extrinsic emitters govern their distinct thermal responses.

Electron paramagnetic resonance (EPR) provides direct evidence of point defects. Both CIS and CIS/ZnS QDs show two defect signals (Fig. S19): $g$ = 2.006 assigned to $V_{Cu}$,[60] confirming abundant intrinsic defects, and $g$ = 1.920 attributed to $Fe^{3+}$ impurities from the magnetic stir bar during synthesis [Fig. 4(d)].[61] CIS/ZnS:Mn QDs exhibit a broadened $Mn^{2+}$-related signal without six-line hyperfine splitting [Fig. 4(e)], indicating enhanced $Mn^{2+}$–$Mn^{2+}$ exchange interaction at high doping levels.[31] This suggests formation of Mn–Mn dimers or clusters that contributes a red-shifted component to the $Mn^{2+}$ emission due to exchange-induced lowering of $^4T_1$ energy, likely contributing to Subband 2. The stronger $Mn^{2+}$ signal relative to $V_{Cu}$ reflects the intrinsically stronger EPR response of $Mn^{2+}$ and partial occupation of $V_{Cu}$ by $Mn^{2+}$, consistent with the doping-induced pronounced optical modification.

In summary, we reveal the coexistence and interplay of intrinsic and extrinsic emissive centers in ultrasmall Mn-doped CIS/ZnS heterostructured QDs. The undoped QDs exhibit donor–acceptor pair recombination from interfacial Cu–In–Zn–S regions. $Mn^{2+}$ doping introduces millisecond-lived emission channels assigned to $Mn^{2+}$ at distorted interfacial region and more symmetric Zn-rich outer region, along with intrinsic nanosecond-scale defect emissions. Temperature-dependent spectroscopy reveals distinct local crystal-field sensitivities: interfacial $Mn^{2+}$ emission is temperature-insensitive, whereas shell $Mn^{2+}$ emission shows pronounced thermal broadening and blue shift, highlighting the role of local-lattice rigidity in electron–phonon coupling. These findings provide a framework for engineering multifunctional photonic materials via spatial control of intrinsic and extrinsic emitters.

See the supplementary material for experimental details and additional characterizations.

This work was supported by the National Natural Science Foundation of China (No. 12274076).

## AUTHOR DECLARATIONS

### Conflict of Interest

The authors have no conflicts to disclose.

### Author Contributions

**Xingyan Zhang**: Conceptualization (equal); Data curation (lead); Formal analysis (lead); Investigation (lead); Methodology (lead); Writing – original draft (lead). **Qin Ling**: Data curation (supporting); Formal analysis (supporting); Investigation (supporting). **Xinyue Wang**: Data curation (supporting). **Xinze Yu**: Data curation (supporting). **Wenwen Lu**: Data curation (supporting). **Jiyang Fan**: Conceptualization (equal); Funding acquisition (lead); Project administration (lead); Supervision (lead); Writing – review & editing (lead).

## DATA AVAILABILITY

The data that support the findings of this study are available within the article and its supplementary material.